# Somewhere in the Chat: Understanding and Supporting Information Recovery in Conversational AI

**Suyoung Kwon**[†]
Carnegie Mellon University
skwon3@andrew.cmu.edu

**Hyunji Jeong**[†]
KAIST
jhyunji@kaist.ac.kr

**Boyoung Kwon**[†]
KAIST
bykwon@kaist.ac.kr

**HyeokJae Cho**[†]
KAIST
hyeok3822@kaist.ac.kr

**Jieun Woo**[†]
KAIST
jieunwoo@kaist.ac.kr

† All authors contributed equally to this work and share first authorship.

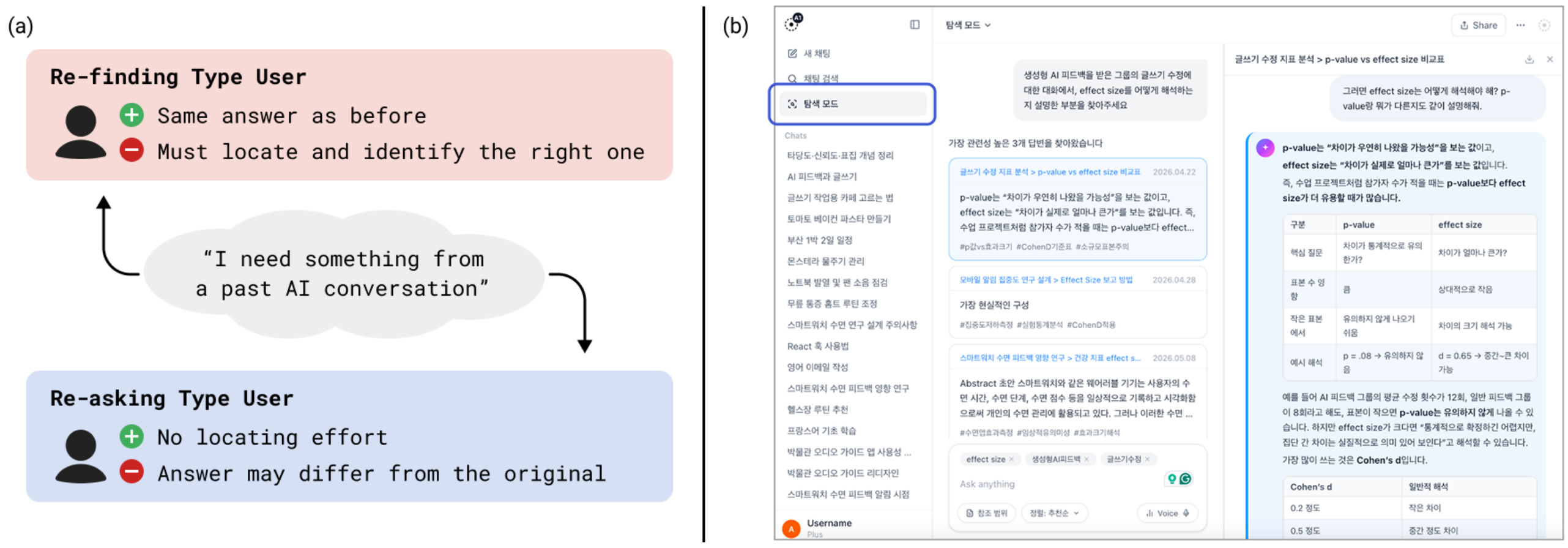

**Figure 1. Information recovery strategies in conversational AI and the proposed Re-finding Mode. (a) When recovering information from past AI conversations, users may re-find a stored response (preserving its wording and context) or re-ask for a new one (immediate but potentially different). (b) Re-finding Mode supports the identification and contextual verification of past responses.**

## Abstract

Unlike conventional information archives, conversational AI allows users to recover previously encountered information by retrieving past responses or generating new ones. However, satisfying the same information need does not necessarily preserve earlier wording, decisions, or context. Through interviews and task observations with eight graduate researchers, we examined re-finding and re-asking as information recovery strategies and their associated challenges. We then designed Re-finding Mode and conducted a formative evaluation with seven participants. Natural-language search and contextual previews helped participants identify and judge candidate responses, while several supporting features were difficult to discover. Our findings highlight the distinction between retrieving relevant information and recovering the intended response, offering design implications for contextual verification and reuse in conversational AI.

## Keywords

Conversational AI, information re-finding, re-asking, personal information management

## 1. Introduction

A graduate researcher working on a proposal remembers that an AI assistant produced a useful table of study conditions. To continue the proposal, the researcher can search for the table, its original prompt, and the reasoning that led to it. They can also describe the study again and ask the assistant to produce a new table. Which approach serves the task depends in part on whether the earlier decisions and wording need to be preserved (Figure 1a).

Conversational AI assistants based on large language models (LLMs), such as ChatGPT, Gemini, and Claude, are used across research activities including literature review, writing, coding, and study design. Their conversation histories can become working archives of drafts, explanations, code, and decisions. The organization of these archives by session and message order can make recovering a specific response difficult. Distinct conversations may have similar titles, and a single conversation may contain multiple answers about the same topic or several versions of one draft.

Prior research on personal information management (PIM) has examined how users retrieve and recognize previously encountered information [1–5, 10]. Conversational AI introduces another possibility: generating a new response instead of locating the original one. However, satisfying the same information need does not necessarily mean recovering the same response. A regenerated answer may be sufficient for recalling a concept but may not preserve the wording, assumptions, or decisions established in earlier interactions. This shifts the focus of information recovery from how users retrieve past information to when they need to preserve it and how they manage its context.

We use *information recovery* to describe what users do when they need information from a prior AI interaction. *Re-finding* seeks the stored response. *Re-asking* seeks a newly generated answer to the same or a closely related information need. A natural-language request to locate a stored response is a form of re-finding. These distinctions let us examine what users are trying to recover independently of whether they type a keyword, browse a history, or express a request in natural language.

We conducted interviews and task observations to examine how graduate researchers recover previously generated AI information and choose between re-finding and re-asking. Rather than treating re-finding as the only recovery strategy, we focus on understanding when the original response matters. Based on these findings, we designed and evaluated Re-finding Mode (Figure 1b) to explore how interfaces can support the identification and contextual verification of past responses when regeneration is not a sufficient alternative. We address three research questions.

This work contributes an empirical account of information recovery strategies in conversational AI and formative design insights into how interfaces can support the identification, contextual verification, and reuse of past responses.

**RQ1.** What information recovery strategies do graduate researchers employ when previously generated AI information is needed again?

**RQ2.** What contextual factors and challenges shape researchers’ choices between re-finding and re-asking?

**RQ3.** What interaction design opportunities can support information recovery, context reconstruction, and reuse in conversational AI?

## 2. Related Work

### 2.1 Personal Information Management

Personal information management concerns how people keep, organize, retrieve, and use information in their work and everyday lives [1]. In a study of Web re-finding, Capra and Pérez-Quiñones found that users often first located an information source and then browsed within it for the target [2]. *Stuff I’ve Seen* leveraged time and other contextual cues to support retrieval of previously encountered material [3]. Elsweiler et al. identified several ways tools can support human memory during personal information management [4]. Teevan et al. [5] distinguished direct retrieval (teleporting) from navigation through successive cues (orienteering). Teevan [10] found that changes in previously encountered search results could hinder recognition and reuse. In conversational AI, users may additionally choose to generate another response, raising questions about when preserving an earlier response matters for information recovery. These accounts help explain why an approximate time, a remembered location, or the form of an output can be useful when exact wording is unavailable.

### 2.2 Revisiting Conversational AI

Chat histories preserve prompts, responses, and revisions, making conversational context important when users revisit earlier work. Gu et al. [6] examined how data workers navigate and make sense of prior analytical conversations, while Yen and Zhao [7] explored how users can selectively reuse conversational memories. Building on these studies, we examine a related but distinct question: when users need previously generated information, do they seek the original response or generate another one? We focus on how this choice relates to task needs, remembered cues, and the preservation of conversational context.

## 3. User Study

### 3.1 Participants and Procedure

Eight graduate researchers (U1–U8) took part. All had used conversational AI for academic or research work, on average 6.25 days per week and 4.5 hours per day. We also interviewed a conversational AI product manager and an LLM engineer for complementary perspectives on product design and technical constraints.

Two interviewers conducted each in-person, semi-structured end-user interview, lasting approximately 30 minutes. Topics included AI use in research, how participants managed their sessions, episodes of finding and reusing prior outputs, and the cues they used. Interviews were audio-recorded with consent. In a separate observation session, each researcher completed two 15-minute tasks. First, they connected a provided paper to their own area to form a research proposal. Then they externalized the proposal through an artifact such as code, a sketch, a diagram, or an experimental design. Participants were encouraged to think aloud, and screen activity was recorded via Zoom. Interview and observation order was counterbalanced.

### 3.2 Analysis

We used bottom-up affinity analysis of participant-level interview and observation summaries to identify recurring behaviors and difficulties of users. Exploratory Ward clustering [8] of ten interview-derived features (search behavior, question behavior, AI tool proficiency, session count, etc.) provided additional insight into behavioral tendencies. U2 was excluded due to missing re-finding measures and U5 due to a single cluster in the initial three cluster solution. Accordingly, six participants were included in the final two-cluster analysis.

## 4. Information Recovery Strategies and Challenges

### 4.1 Information Recovery Strategies

We identified two information recovery strategies, re-finding, and re-asking, with corresponding behavioral tendencies in the earlier exploratory clustering analysis.

**Re-finding.** Participants treated prior AI responses as reusable knowledge resources, locating them through sidebar search, scrolling, Cmd/Ctrl+F, or remembered dates and positions to preserve their original content and context.

**Re-asking.** Participants prioritized task continuation by generating another response instead of locating the original one, reducing search effort while accepting possible differences in the regenerated response.

These strategies reflected habitual tendencies rather than fixed user categories. Participants could switch between them depending on task urgency, remembered cues, and the value of preserving prior context. Re-finding was particularly relevant when the original wording or an earlier decision needed to be preserved, whereas re-asking offered an alternative when a new response could satisfy the current information need.

### 4.2 Challenges in Information Recovery

Participants reported lower satisfaction with re-finding (2.50/5) than with reusing responses once found (3.17/5), suggesting that locating and recognizing the intended response was a major difficulty.

**Challenges in re-finding.** Participants struggled to retrieve older responses as memory cues weakened over time. Repeated expressions within long conversations produced similar search results, making it difficult to identify the intended response. Navigating to a specific location within a lengthy conversation also required considerable effort.

**Challenges in re-asking.** Regenerating responses could introduce uncertainty about whether earlier information and context would be preserved. Participants also reported difficulties controlling which parts of past conversations the AI should reference and perceived delays associated with accumulated personal memory.

**Shared challenges.** Six of the eight participants searched across multiple sessions, while none manually edited automatically generated session titles. Similar or uninformative titles made relevant conversations difficult to distinguish. Five participants saved selected responses in external tools, reflecting the limitations of existing conversation management interfaces.

These findings highlight the need to support retrieval from incomplete cues, contextual verification, and selective reuse of prior context.

## 5. Core Function Derivation and Prototype Design

| Pugh criterion (weight) | Core function | Prototype feature |
| --- | --- | --- |
| C3. Finding past answers without exact keywords (5) | Search semantically | F1. Natural Language Search Bar |
| C2. Control over search scope and reference context (4) | Set reference scope | F2. Smart Scope Chips |
| C4. Prioritizing highly relevant results (4) | Rank by relevance | F3. Reason Tags |
| C5. Judging result relevance before opening (4) | Preview candidate content | F4. Hover Preview |
| C6. Quick navigation to the original conversation (3) | Open original conversation | F5. Pinned Split View |
| C1. Understanding conversation structure and location (3) | Structure sessions | F6. Section Minimap |

### 5.1 Requirements and Function Selection

We derived six use cases covering conversation retrieval, candidate disambiguation, response-level navigation, selective context reuse, efficient follow-up questioning under heavy personal memory load, and session identification. We consolidated their requirements into 19 design requirements, including two overarching principles: minimizing interaction complexity (R18) and prioritizing relevant context (R19). We prioritized 17 candidate functions using a weighted Pugh matrix, weighting six criteria from 3 to 5 based on the frequency and severity of participant-reported difficulties. Six core functions were selected to support retrieval, candidate judgment, and contextual reconstruction (Table 1).

**Table 1. Mapping of weighted design criteria, selected core functions, and prototype features.**

### 5.2 Re-finding Mode

We explored three design alternatives using a morphological chart and selected a design emphasizing minimal-effort re-finding and context preservation. The resulting click-through prototype, Re-finding Mode, explores how reducing retrieval and contextual reconstruction effort can support information recovery.

Table 1 maps the six core features to the design criteria they address, and Figure 2 illustrates their roles in the interface. Together, they support three stages of re-finding: retrieval from natural-language cues with scope control (F1–F2), candidate verification through reason tags and contextual previews (F3–F4), and re-entry into the original conversation with structural navigation (F5–F6).

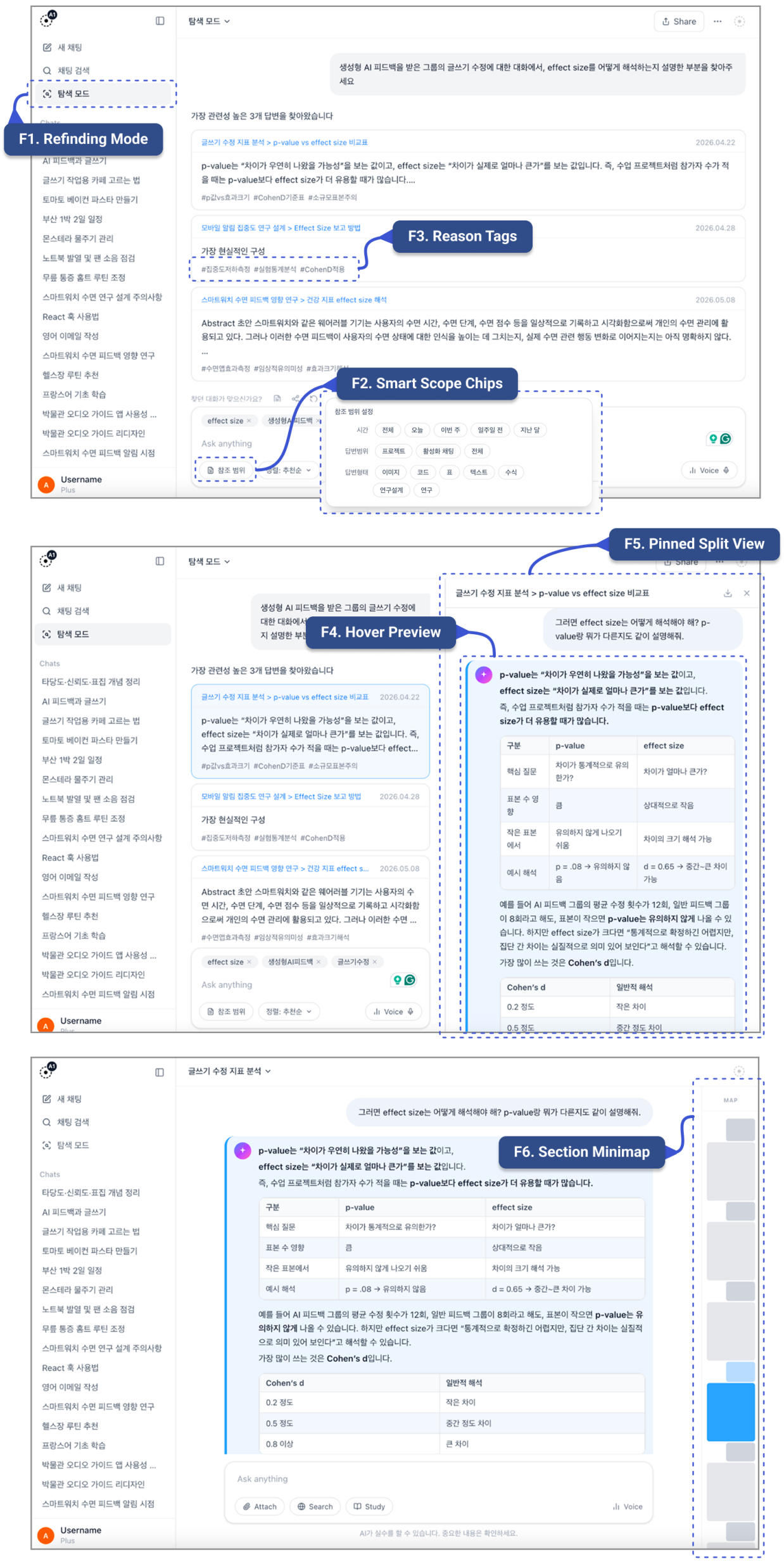

**Figure 2. Overview of Re-finding Mode: (F1) Natural Language Search Bar, (F2) Smart Scope Chips, (F3) Reason Tags, (F4) Hover Preview, (F5) Pinned Split View, and (F6) Section Minimap.**

## 6. User Evaluation

### 6.1 Method

Seven graduate students participated. Based on their usual re-finding strategies, they were divided into a Search Group (P1–P3) and a Non-Search Group (P4–P6). One participant (P7), who consistently preferred re-asking as their primary strategy rather than searching or scrolling (distinct from the mixed habits of the Non-Search Group), was included as an exploratory Question-type case. Interface (existing vs. prototype) was a within-subjects factor and user group a between-subjects factor.

To control for differences in personal histories, all participants used the same researcher-constructed archive. It represented six weeks of conversations by a fictitious second-year master's student and consisted of 18 sessions: six target sessions (S1–S6), six distractor sessions, and six unrelated sessions. We built two parallel task sets of matched difficulty (A and B), each with four task types. Each task was designed to test specific prototype features (Table 2). Each task had a three-minute limit, and interface order and task-set assignment were partially counterbalanced across three sequences.

**Table 2. Evaluation tasks across two task sets and corresponding prototype features.**

| Set | Task type | Task | Related features |
|---|---|---|---|
| A1 | Direct Navigation (Teleporting) | Find the interpretation of “effect size” explained while discussing research findings. | F1, F3, F5 |
| A2 | Progressive Search (Orienteering) | Find the table summarizing research conditions in a notification study design. | F1, F2, F4, F6 |
| A3 | Direct Navigation + Distractor | Revisit the validity explanation in the context of user testing. | F2, F3 |
| A4 | Reuse Task | Find the final abstract draft on smartwatch sleep research and continue writing. | F1, F5, F6 |
| B1 | Direct Navigation (Teleporting) | Find the slide structure outline for a museum audio guide presentation. | F1, F3, F5 |
| B2 | Progressive Search (Orienteering) | Find the table comparing papers related to writing. | F1, F2, F4, F6 |
| B3 | Direct Navigation + Distractor | Revisit the reliability explanation after confusing it with validity. | F2, F3 |
| B4 | Reuse Task | Find the explanation of sampling methods and ask a follow-up question. | F1, F5, F6 |

We evaluated the prototype on three dimensions. Usefulness concerned whether users could find and reuse the correct answer, usability whether they could finish with low effort, and affect whether they felt confident and satisfied. We collected task success, completion time, per-task quick ratings (7-point scale), post-condition NASA-TLX [9] and survey items, per-feature discoverability and understanding ratings, and post-session interviews.

## 6.2 Results

**Overall.** Across the six main participants, the prototype condition scored higher than the existing interface on average in usefulness, usability, and affect (Figure 3).

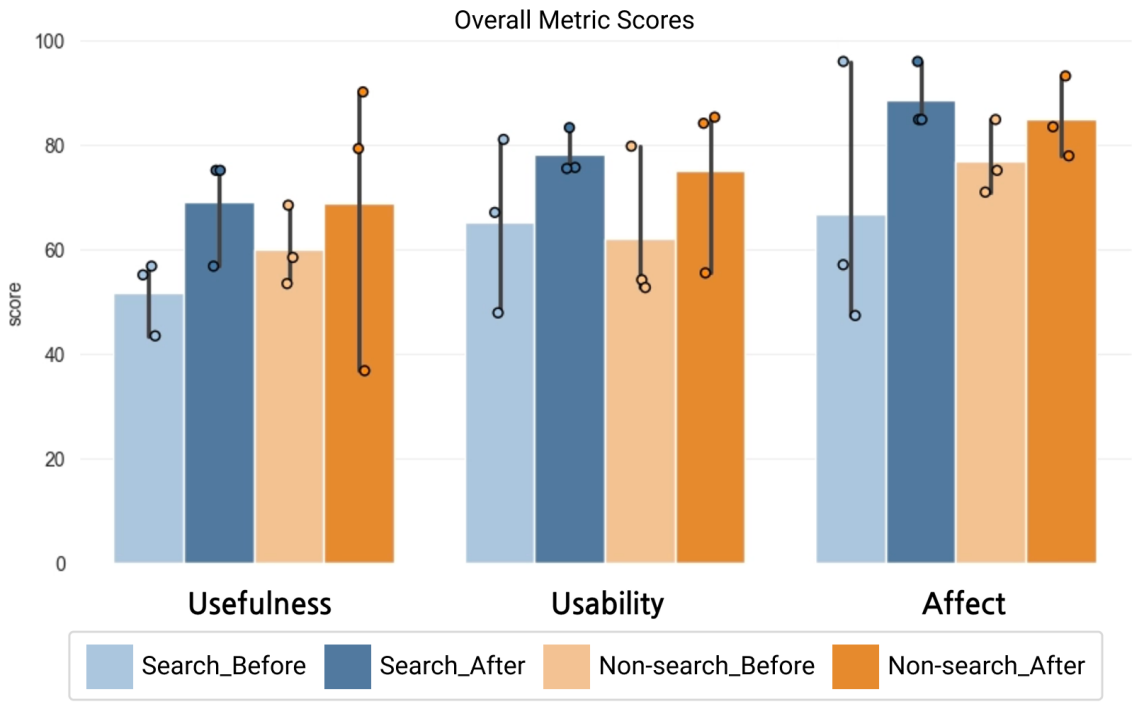

**Figure 3. Mean usefulness, usability, and affect scores by interface condition and participant group (Search and Non-Search Groups).**

NASA-TLX showed improvements especially in frustration and perceived performance. The magnitude of this effect, however, varied across participants, both in task success and in subjective ratings (Figure 4).

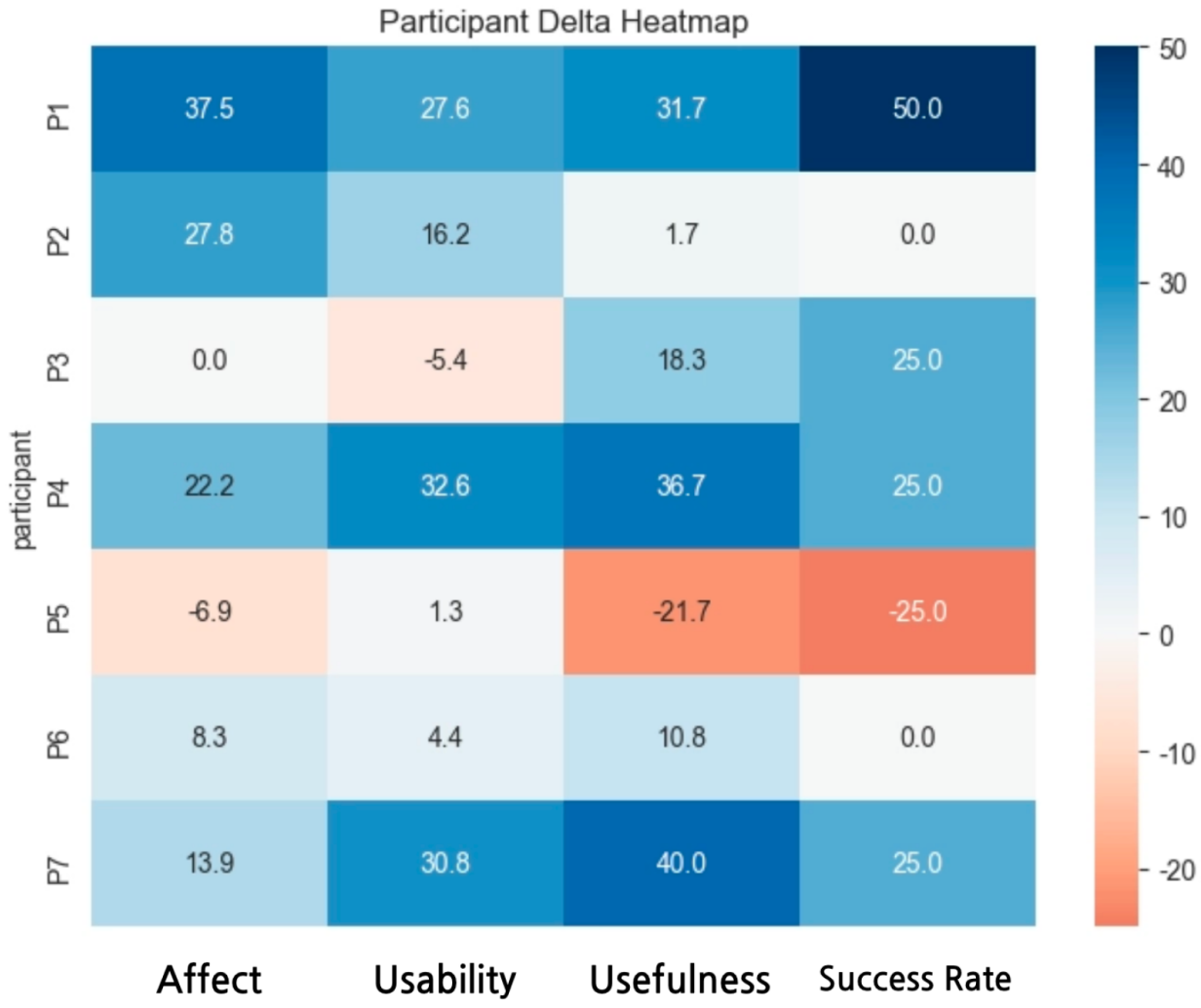

**Figure 4. Differences in evaluation outcomes between the existing interface and the prototype for each participant. Task success differences are expressed in percentage points. P7 is included as an exploratory case.**

Task success increased for three participants (P1 by 50 percentage points), stayed unchanged for two, and decreased for one (P5, by 25 percentage points). The Search Group improved relatively consistently, while the Non-Search Group varied more. P5 did not discover the scope chips or reason tags, had difficulty distinguishing an initial abstract draft from a revised version, and reported lower confidence in an unfamiliar archive. The Question-type participant P7 improved task success by 25 percentage points but said the system found results quickly without making them sure the results were correct.

**By task type.** The progressive search task improved for both groups, making it the task most closely aligned with the prototype’s core purpose. Direct navigation worked well for the Search Group, consistent with their re-finding orientation, who were comfortable searching with specific cues, but decreased for the Non-Search Group. In the distractor task, participants reached plausible candidates but did not always gain enough confidence to pick the correct one among similar candidates. In the reuse task, the path from finding an answer to returning to the original conversation and continuing work was especially useful for the Non-Search Group.

**By feature.** Natural-language search (F1) was readily discovered, while hover previews (F4) helped participants inspect candidates without repeatedly opening conversations. Pinned Split View (F5) supported reuse tasks. In contrast, scope chips (F2), reason tags (F3), and the section minimap (F6) were often overlooked or difficult to interpret. P7 expressed scope conditions directly in the query.

**Candidate judgment and confidence.** Participants judged candidates using session titles, preview content, dates, and the original conversational context. Confidence formed when the wording of a result matched the task cue, or when the date, surrounding context, and output format matched their expectations. Confusion arose in four situations: when memory did not match the stored conversation, when similar concepts or sessions coexisted, when multiple versions of the same content existed, and when a session title did not reflect its content.

# 7. Discussion and Design Implications

**Information recovery beyond retrieval.** Our findings suggest that recovering information in conversational AI does not always require retrieving the original response. Re-finding preserves earlier content and context but requires users to locate and recognize the intended response. Re-asking may reduce navigation effort but requires users to articulate relevant intentions and context again [11]. These strategies therefore involve different forms of effort. Conversational interfaces should accommodate both strategies according to what users need to preserve or reconstruct.

**Scope control within the query.** F2 was rarely discovered, yet P7 expressed scope conditions directly in a natural-language query. This suggests extracting scope chips automatically from the query. For example, from “the table from this week,” the system could surface “this week” and “table” as chips near the search bar and let users edit them.

**From relevance to response identification**. A relevant search result is not necessarily the response a user intends to recover. This distinction was evident when participants encountered similar concepts or multiple versions of a draft. Consistent with prior work on recognition and reuse [10], our findings suggest that retrieval interfaces should provide evidence that helps users recognize the intended response. In conversational AI, this evidence may include the original prompt, surrounding messages, dates, and version information.

**More intuitive structure visualization.** F6 should clearly distinguish user prompts from AI responses and highlight both the current location and the retrieved result. Showing the minimap only for very long conversations could also improve its relevance.

**Balancing simplicity and discoverability.** These results can also be read through design principle R18. Keeping the supporting features small and unobtrusive so as not to complicate the flow led to a different problem: they went unnoticed. The slight decrease in usability for P3 (−5.4), who was already comfortable with conventional search, likewise suggests that a new flow can add overhead. Balancing low interaction complexity against feature discoverability is therefore a key challenge for future design.

## 8. Limitations

The sample was small (three Search Group participants, three Non-Search Group participants, and one Question-type participant), so the findings should be read as formative usability insights. Participants used a researcher-constructed archive rather than their own histories, which does not capture the familiarity and memory cues of a personal archive. The evaluation focused on recovering stored responses and did not directly compare re-finding with re-asking or examine selective context reuse in subsequent questions. As the prototype was click-through, the evaluation examined interaction design rather than the performance of a fully functional retrieval system.

## 9. Conclusion

Conversational AI offers two ways to recover previously encountered information: re-finding an existing response and re-asking for another one. Our user study suggests that researchers choose between these strategies depending on remembered cues, task urgency, and the value of preserving earlier context. A formative evaluation of Re-finding Mode further illustrated the importance of contextual evidence when identifying and judging past responses. These findings inform the design of conversational interfaces that support information recovery, contextual verification, and task continuation.

## Acknowledgements

We thank the eight graduate researchers and the seven evaluation participants who generously shared their time and experiences. We are also grateful to Bongmin Na (Deepgrove) and Soyeon Kim (LG AI Research) for contributing their professional insights and expertise to this study.